\documentclass[manuscript,nonacm]{acmart}

\usepackage{tcolorbox}
\usepackage{multirow}
\usepackage{listings}
\usepackage{soul}

\usepackage{enumitem}
\usepackage{pifont}
\usepackage{xurl}
\newcommand{\datasetcheckmark}{\ding{51}}
\setlist[itemize]{nosep}
\setlist[enumerate]{nosep}

\newtcolorbox{summarybox}[1][]{
  sharp corners,
  boxrule=0.2mm,
  colback=yellow!15!white,
  left=0.8mm,right=0.8mm,top=0.6mm,bottom=0.6mm,
  before skip=4pt, after skip=4pt,
  #1,
}

\AtBeginDocument{%
  }

\begin{document}

\title{A Closer Look at the Quality of NPM Dataset for Malicious Code Detection}

\author{Xuetao Li}
\email{xuetaoli@bit.edu.cn}
\affiliation{%
  \institution{Beijing Institute of Technology}
  \city{Beijing}
  \country{China}
}

\author{Yuxia Zhang}
\authornote{Corresponding author.}
\email{yuxiazh@bit.edu.cn}
\affiliation{%
  \institution{Beijing Institute of Technology}
  \city{Beijing}
  \country{China}
}

\author{Bohan Wang}
    \email{bohanwang@bit.edu.cn}
\affiliation{%
  \institution{Beijing Institute of Technology}
  \city{Beijing}
  \country{China}
}

\author{Bihuan Chen}
    \email{bhchen@fudan.edu.cn}
\affiliation{%
  \institution{Fudan University}
  \city{Shanghai}
  \country{China}
}

\author{Yiheng Huang}
    \email{yihenghuang23@m.fudan.edu.cn}
\affiliation{%
  \institution{Fudan University}
  \city{Shanghai}
  \country{China}
}

\author{Hui Liu}
\email{liuhui08@bit.edu.cn}
\affiliation{%
  \institution{Beijing Institute of Technology}
  \city{Beijing}
  \country{China}
}

\renewcommand{\shortauthors}{Li et al.}

\begin{abstract}
The rapid growth of the NPM ecosystem has raised concerns over malicious packages and supply chain attacks. Numerous approaches for detecting malicious code have been proposed and evaluated on public datasets, often reporting near-perfect performance. However, continuing attack incidents motivate a closer examination of the datasets used for evaluation.
In this paper, we conduct the first comprehensive empirical study on the quality of datasets for NPM malicious code detection, focusing on sample duplication, attack-type coverage, and detection complexity. We find that existing datasets exhibit severe semantic duplication, with on average 65.5\% of samples being lightweight variants of the same attack behaviors; severe attack-type skew; and limited complexity, where most attacks are explicitly and immediately triggered. To study how these properties affect reported performance, we construct a curated dataset by removing duplicates and annotating malicious-types across five public datasets.
We reproduce four state-of-the-art detection approaches on the curated dataset and evaluate their performance under different settings. Our results show that semantic duplication, attack-type imbalance, and low-complexity samples substantially affect reported performance, reducing recall by up to 20\%. We discuss the implications and provide actionable recommendations for constructing and evaluating future datasets for software supply chain security.

\end{abstract}



\maketitle

\section{Introduction}
\label{sec:introduction}
Software reuse has become a widely used strategy to improve development efficiency and reduce costs \cite{krueger1992software}, forming complex supply chain ecosystems. The rise in supply chain attacks, where attackers inject malicious code through compromised dependencies or distribution channels, has raised significant security concerns. As reported by Sonatype\footnote{\url{https://www.sonatype.com/}} in 2024 \cite{sonatype2024supplychain}, supply chain attacks grown by 156\% year-over-year. The JavaScript (JS) and TypeScript (TS) ecosystem, anchored by the NPM package repository, has become a prime target for attacks because of its openness, massive scale, and large developer user base. 

In response to this escalating threat, a spectrum of automated detection paradigms has emerged, ranging from traditional static analysis to modern approaches leveraging Machine Learning (ML) and Large Language Models (LLMs). Many of these approaches boast near-perfect efficacy; for example, Zahan et al. reported an F1 score of 97\% \cite{zahan2024leveraging}. An important, yet often easily overlooked, assumption underlying this body of work is that publicly available malicious code datasets provide a reliable ground truth for evaluation. Reported performance metrics are widely interpreted as evidence that these approaches can mitigate real-world threats. However, there is a noticeable gap between the high accuracy reported in research and the increasing number of successful attacks in real-world applications. 
This discrepancy suggests that the perceived progress may be illusory, as the validity of detection models is inextricably tied to the quality of the underlying benchmarks.

Recent studies have more or less called the robustness of these datasets into question. For instance, Williams et al. \cite{williams2025research} and Yu et al. \cite{yu2024maltracker} emphasize the lack of diversity in attack types across datasets and note that many datasets fail to adequately distinguish among different kinds of attacks. Likewise, recent detection approach-oriented studies already signal that dataset repetition or overlap is a practical concern, but usually only through study-specific cleaning or reconstruction steps rather than a shared and well-documented deduplication protocol \cite{huang2024donapi, huang2024spiderscan, wang2025malpacdetector}. This means the community has noticed the data quality problems, yet we still do not know how severe they have impacted the performance of current detection approaches. %
More fundamentally, most datasets suffer from a lack of rigorous, verifiable ground-truth annotations at the behavioral level. Labels are often inherited or propagated without proper validation, which makes it unclear what a model is actually detecting.

The critical issue is that we still lack a comprehensive understanding of the extent to which these quality issues impact the evaluation of detection approaches. Specifically, it is unclear how much dataset flaws, such as semantic redundancy or attack-type imbalance, distort the reported performance. Without this understanding, the reported effectiveness of detection methods cannot be trusted, as evaluation results may reflect dataset artifacts rather than true generalization to real-world attacks. %

In this paper, we bridge this gap by conducting a comprehensive empirical study on the quality of NPM malicious code datasets guided by four research questions. First, to what extent do existing NPM malicious code datasets contain semantically duplicated samples (RQ1)? Rather than treating duplication as a newly discovered phenomenon, we quantify its prevalence across multiple widely reused datasets, compare how different clone granularities change the resulting effective dataset size, and analyze how it constrains the effective diversity available for evaluation. Second, how diverse are the attack types represented in current datasets (RQ2)? Our goal is
to examine which malicious types are actually covered by current benchmarks and therefore exercised during detection approach evaluation. Third, what complexity characteristics do the malicious samples exhibit when viewed through attack visibility, implementation complexity, and benign distinguishability, and how do these characteristics shape relative detection complexity (RQ3)? Finally, we explore how these quality issues affect the evaluation outcomes of detection approaches (RQ4). Answering this question helps determine whether and to what extent dataset quality should be explicitly addressed when developing and evaluating future detection approaches.

To answer these questions, we surveyed 26 representative research works, identified seven publicly referenced datasets for empirical analysis. Firstly, we perform semantic deduplication using Type-3 code clone detection \cite{ain2019systematic}, revealing that on average 65.5\% of samples in widely used datasets are lightweight variants of the same underlying attack pattern.
Secondly, we conduct large-scale attack-type annotation with LLM assistance and human validation, and find that existing datasets are heavily dominated by a small number of malicious behaviors, for example, data stealing and tracking together accounting for over 45\%--87\% of observed malicious types, while other attack types are severely underrepresented.
Thirdly, we design a multi-dimensional metric suite capturing attack visibility, implementation complexity, and similarity to benign packages, and show that most malicious samples are explicitly triggered, structurally shallow, and easy to distinguish from benign code.

Finally, to quantify the practical impact of these issues, we construct a curated dataset for RQ4 from five public datasets after deduplication, LLM-assisted attack-type annotation, and complexity scoring. This curated dataset provides explicit controls over sample duplication, attack-type balance, and detection complexity under a shared protocol.
Using these controlled variants, we demonstrate how dataset curation choices, i.e., deduplication, attack-type diversity, and complexity sampling, affect the reported effectiveness of the detection approaches. We reproduced four state-of-the-art (SOTA) detection approaches, i.e., \cite{wang2025malpacdetector, sejfia2022practical, zhang2025killing, zahan2024leveraging}, and confirmed that evaluation outcomes are highly sensitive to dataset artifacts, and that common evaluation practices can overestimate detection performance by up to 20\% recall. Notably, while all evaluated approaches are affected by these factors to varying degrees, some methods exhibit more stable performance under controlled dataset settings, highlighting the importance of dataset-aware evaluation when interpreting reported results.
These findings suggest that widely reported improvements in detection accuracy may partially reflect artifacts of dataset construction rather than genuine advances in security capability.

In summary, this paper makes the following contributions:
\begin{itemize}
\item \textbf{Empirical Study:} We conduct an extensive quantitative analysis of existing NPM malicious code datasets, uncovering widespread issues of duplication, attack-type skew, and limited complexity. %
\item \textbf{Impact Analysis:} Through evaluating SOTA approaches, we demonstrate that these dataset flaws can materially change the reported performance of representative detection paradigms. And the detection capabilities of rare samples are masked by the overly optimistic detection capabilities of the majority of samples.
\item \textbf{Curated Dataset:} We create a curated dataset that removes semantic duplication, fills ground-truth gaps through annotation, and attaches complexity labels to support future follow-up studies.
\end{itemize}

\section{Related Work}
\label{sec:related_work}

In this section, we review relevant literature along three dimensions:  software supply chain attacks and malicious package ecosystems, malicious code detection approaches for open-source package repositories, and existing datasets and their limitations. This spectrum of studies is closely related to our work.

\subsection{Software Supply Chain Security}

Software supply chain security concerns the integrity of software components and dependencies throughout their development and distribution lifecycle.
Modern software ecosystems increasingly rely on open-source package repositories, such as NPM and PyPI, which has made them attractive targets for large-scale supply chain attacks \cite{reichert2024software}.

Malicious code injection is one of the most prevalent attack vectors in these ecosystems \cite{zhao2024models}.
Attackers exploit the openness and trust assumptions of package managers through approaches such as name typosquatting, dependency confusion, account hijacking, and repository poisoning \cite{sonatype2024supplychain}.
These attacks enable malicious code to propagate widely through dependency graphs, often affecting thousands of downstream projects with minimal attacker effort.

\subsection{Malicious Code Detection}

A substantial body of research has proposed automated approaches for detecting malicious packages in open-source ecosystems, particularly for JS and Python programming languages.
These approaches can be broadly categorized into rule-based detection, learning-based detection, and LLM-based detection. Table \ref{tab:methods} presents an overview of 16 representative methods.

\begin{table}[!b]
\centering
\caption{NPM malicious code detection methods and their technical paradigms}
\label{tab:methods}
\setlength{\tabcolsep}{1pt} 
\renewcommand{\arraystretch}{1.1}

\begin{minipage}[t]{0.46\textwidth}
\centering
\begin{tabular}{l c c c c c c}
\toprule
Method & Year & Meta  & Static  & Dynamic  & ML & LLM \\
\midrule
\textsc{JAST} \cite{fass2018jast}         & 2018 &      & \datasetcheckmark &      & \datasetcheckmark &      \\
\textsc{JSTAP} \cite{fass2019jstap}       & 2019 & \datasetcheckmark & \datasetcheckmark &      & \datasetcheckmark &      \\
Garrett et al. \cite{garrett2019detecting}      & 2019 & \datasetcheckmark & \datasetcheckmark &      & \datasetcheckmark &      \\
\textsc{Amalfi} \cite{sejfia2022practical} & 2022 & \datasetcheckmark & \datasetcheckmark &      & \datasetcheckmark &      \\
Ohm et al. \cite{ohm2022feasibility}             & 2022 &      & \datasetcheckmark &      & \datasetcheckmark &      \\
\textsc{Latch} \cite{wyss2022wolf}        & 2022 &      &      & \datasetcheckmark &      &      \\
\textsc{SAP} \cite{ladisa2023feasibility}  & 2023 & \datasetcheckmark & \datasetcheckmark &      & \datasetcheckmark &      \\
\textsc{DONAPI} \cite{huang2024donapi}    & 2024 & \datasetcheckmark & \datasetcheckmark & \datasetcheckmark & \datasetcheckmark &      \\
\bottomrule
\end{tabular}
\end{minipage}
\hfill %
\begin{minipage}[t]{0.52\textwidth}
\centering
\begin{tabular}{l c c c c c c}
\toprule
Method & Year & Meta  & Static  & Dynamic  & ML & LLM \\
\midrule
\textsc{SpiderScan} \cite{huang2024spiderscan} & 2024 &      & \datasetcheckmark & \datasetcheckmark & \datasetcheckmark & \datasetcheckmark \\
\textsc{OSCAR} \cite{zheng2024towards}      & 2024 &      &      & \datasetcheckmark &      &      \\
\textsc{PROFMAL} \cite{huang2025profmal}  & 2025 &      & \datasetcheckmark & \datasetcheckmark & \datasetcheckmark & \datasetcheckmark \\
\textsc{IRIS} \cite{li2024iris}           & 2025 &      & \datasetcheckmark &      &      & \datasetcheckmark \\
\textsc{MalPacDetector} \cite{wang2025malpacdetector} & 2025 &      & \datasetcheckmark &      &      & \datasetcheckmark \\
\textsc{SocketAI} \cite{zahan2024leveraging} & 2025 &      & \datasetcheckmark &      &      & \datasetcheckmark \\
\textsc{Cerebro} \cite{zhang2025killing}  & 2025 & \datasetcheckmark & \datasetcheckmark &      &      & \datasetcheckmark \\
\textsc{EMPHunter} \cite{liang2026emphunter} & 2026 &      & \datasetcheckmark &      & \datasetcheckmark &      \\
\bottomrule
\end{tabular}
\end{minipage}
\end{table}

\textit{Rule-based and static/dynamic analysis approaches.}
Early detection approaches rely on expert-defined rules and program analysis to identify suspicious patterns in package metadata, installation scripts, and source code \cite{pfretzschner2017identification, garrett2019detecting}.
Static analysis approaches, such as feature scanning, abstract syntax tree (AST) analysis, and data-flow or taint analysis, are commonly employed to detect risky behaviors, including unauthorized network access or command execution. These methods are interpretable and efficient, and can be applied at scale without executing suspicious code.

In contrast, dynamic analysis approaches observe package behavior during execution to identify malicious activities that may not be evident from static code alone, such as environment-dependent triggers.
While dynamic analysis can reveal behaviors that evade static inspection, it incurs substantially higher computational cost and complexity, and may suffer from limited code coverage due to trigger conditions or environment dependence.
As a result, dynamic analysis is often adopted selectively or in combination with static approaches rather than as a standalone solution \cite{huang2024donapi, huang2024spiderscan, huang2025profmal}. 

Despite their complementary strengths, both static and dynamic analysis remain vulnerable to previously unseen attack patterns and sophisticated obfuscation \cite{likarish2009obfuscated}, motivating the exploration of learning-based and hybrid detection approaches.

\textit{Learning-based detection.}
To overcome the limitations of rule-based approaches, ML approaches have been widely adopted.
These methods extract features from package metadata or source code and train classifiers to distinguish malicious from benign packages.
Notable examples include \textsc{Amalfi} \cite{sejfia2022practical}, which combines ML with provenance analysis and clone detection, and \textsc{DONAPI} \cite{huang2024donapi}, which leverages API call sequences extracted from static and dynamic analysis. More recently, EMPHunter \cite{liang2026emphunter} adopts script embedding and density-based clustering to identify outlier installation scripts without relying on hand-crafted malicious rules. As for deep learning models based on code semantics, such as \textsc{Cerebro} \cite{zhang2025killing}, have demonstrated strong performance by learning contextual representations of code across ecosystems.

\textit{LLM-based and hybrid approaches.}
With the emergence of LLMs, recent work has explored their application to malicious code detection.
LLMs have been used for semantic code understanding, taint analysis, and iterative reasoning about suspicious behaviors \cite{li2024iris, zahan2024leveraging}.
For example, \textsc{SocketAI} \cite{zahan2024leveraging} uses LLMs to reason directly over NPM package artifacts and assess whether a package is malicious, representing an early detection approach that relies on semantic judgment rather than manually engineered features alone.
However, due to the high inference cost of LLMs, many systems adopt hybrid architectures in which LLMs serve as feature extractors or teacher models, while lightweight classifiers perform final detection.
Representative systems include \textsc{SocketAI} \cite{zahan2024leveraging}, \textsc{SpiderScan} \cite{huang2024spiderscan}, \textsc{PROFMAL} \cite{huang2025profmal}, and \textsc{MalPacDetector} \cite{wang2025malpacdetector}.

While these approaches differ substantially in modeling assumptions and implementation, they are typically evaluated on a small number of publicly referenced datasets. Reported improvements are therefore tightly coupled to the properties of the underlying datasets.

\subsection{Malicious Code Datasets}

Several datasets have been proposed to facilitate empirical evaluation of malicious package detection approaches, as summarized in Table \ref{tab:datasets}.
These datasets differ in scale, collection methodology, and labeling practices. Despite these differences, there exists substantial overlap among them. In particular, several more recent datasets \cite{zhou2025analysis, zahan2024malwarebench, wang2025malpacdetector} are largely derived from or constructed upon the BKC \cite{ohm2020backstabber}. This is primarily because BKC is one of the earliest publicly available NPM malicious code datasets and has been widely adopted as a foundational source in subsequent dataset construction.

\begin{table}[h]
\centering
\caption{Overview of NPM datasets surveyed in this study}
\label{tab:datasets}
\setlength{\tabcolsep}{4pt}
\renewcommand{\arraystretch}{1.05}
\begin{tabular}{l c c c c c}
\toprule
Dataset & \#Malicious & \#Benign & Last Updated & Labeled & Origin \\
\midrule
\textsc{Backstabber's Knife Collection (BKC)} \cite{ohm2020backstabber}
& 2{,}137 & -- & 2020 & Partial & Academia \\
\textsc{Maloss} \cite{duan2021measuring}
& 578 & -- & 2021 & -- & Academia \\
\textsc{MalGraph} \cite{zhou2025analysis}
& 3{,}965 & -- & 2024 & -- & Academia \\
\textsc{MalwareBench} \cite{zahan2024malwarebench}
& 4{,}303 & 7{,}149 & 2024 & -- & Academia \\
OSCAR \cite{zheng2024towards}
& 500 & 1{,}500 & 2024 & -- & Industry \\
\textsc{MalnpmDB} \cite{wang2025malpacdetector}
& 3{,}258 & 4{,}051 & 2025 & -- & Academia \\
\textsc{Datadog} \cite{OpenSourceDatasetMaliciousSoftwarePackages}
& 5{,}423 & -- & 2025 & -- & Industry \\
\bottomrule
\end{tabular}
\end{table}

Williams et al. \cite{williams2025research} and Yu et al. \cite{yu2024maltracker} note that existing malicious datasets lack diversity and often fail to distinguish among different attack types. However, the attack-type distribution after semantic deduplication and its impact on detection approach evaluation have not been studied.
At the same time, recent malicious detection studies implicitly reflect similar concerns by adopting their own data cleaning or benchmark reconstruction procedures before evaluation  \cite{huang2024donapi,huang2024spiderscan,wang2025malpacdetector}. These efforts are valuable, but different studies use different cleaning rules and are typically reported as preprocessing details rather than as a shared protocol. As a result, prior work does not reveal how much the final benchmark depends on the chosen deduplication criterion, nor whether inconsistent deduplication practices make reported gains across papers difficult to compare.
However, these observations remain largely qualitative, and the extent to which dataset construction choices affect evaluation outcomes has not been systematically quantified.

To complement prior work, our study focuses explicitly on the quality and structure of existing datasets.
By analyzing duplication, attack-type diversity, and complexity across multiple datasets and reevaluating representative detection approaches under controlled dataset variants, we empirically demonstrate how dataset artifacts can systematically bias evaluation results.
Rather than introducing yet another dataset, we provide a curated dataset to support more reliable and interpretable evaluation of malicious code detection approaches.

\section{RQ1: To what extent do existing NPM malicious code datasets contain semantically duplicated samples?}
\label{sec:rq1}

Evaluating the extent of semantic duplication in a dataset is crucial because duplicate samples between the training and test sets can lead to data leakage, resulting in overly optimistic detection performance estimates.
Prior studies have already recognized duplication as a practical concern and often incorporate dataset-cleaning or deduplication steps into their workflows \cite{ladisa2023feasibility, huang2024spiderscan, huang2024donapi, wang2025malpacdetector, sejfia2022practical, liang2023needle}.
However, these deduplication procedures are different from each other and often narrowly defined, e.g., some remove packages with identical contents or identical malicious files \cite{huang2024spiderscan, wang2025malpacdetector}, and some eliminate overlaps across data sources \cite{sejfia2022practical}. Thus, we still lack a generally recognized extent of malicious duplication. %

\subsection{Method}

To assess redundancy in existing NPM malicious code datasets, we analyze duplicate groups using code clone analysis.
In the standard taxonomy of code clones \cite{ain2019systematic}, Type-1 clones correspond to exact copies, Type-2 clones allow systematic renaming and formatting changes, and Type-3 clones further permit statement-level modifications such as insertion, deletion, or reordering of code fragments while preserving overall semantics. 
The Type-2 baseline captures stricter package-level equivalence after normalization, whereas the Type-3 criterion captures lightweight variants that preserve the same malicious behavior but differ in non-essential implementation details. Type-2 clone granularity may fail to eliminate lightweight malicious variants that are syntactically different but behaviorally equivalent for downstream detection approaches. For example, in the BKC dataset \cite{ohm2020backstabber}, \texttt{realm-postgres-adapters@1.0.0} and \texttt{samples-bootstrap-theme@1.0.0} are treated as distinct under Type-2 deduplication due to minor package-specific literal differences. However, Type-3 deduplication groups them together, with a script similarity of 0.846 and a file similarity of 1.000. More importantly, the two packages yield identical static feature sequences in the detection pipeline, as their JavaScript payloads are identical and follow the same information-stealing and exfiltration template. This example shows why Type-2 deduplication can underestimate semantic redundancy. %
Because prior deduplication practices in this area largely correspond to exact matching or Type-2-style equivalence \cite{huang2024spiderscan, huang2024donapi, wang2025malpacdetector, sejfia2022practical, liang2023needle}, we report Type-2 deduplication as a stricter baseline and use Type-3 deduplication as the primary criterion for semantic duplication.

Specifically, for the Type-3 deduplication method, we follow the approach of Allamanis and Miltiadis \cite{allamanis2019adverse} to detect Type-3 code clones via two stages of similarity comparison:
(1) \textbf{Coarse filtering}: a set-based Jaccard similarity with a threshold of 0.80 to identify candidate clone pairs.
(2) \textbf{Fine-grained matching}: a multiset-based Jaccard similarity with a threshold of 0.95, which preserves token frequency information and enables fine-grained comparison.
The thresholds %
are selected based on established practices in large-scale code clone detection \cite{allamanis2019adverse} and multiple rounds of empirical evaluation to balance precision and recall. 

Two packages are considered semantically duplicated only if all of the following conditions are satisfied: 
(1) Their file path sets are identical; 
(2) Each pair of corresponding source files passes both the coarse filtering and fine-grained matching thresholds. 
Finally, all duplicate pairs are aggregated into equivalence groups, and a single representative sample is retained from each group to eliminate redundant malicious behavior instances.

For the Type-2 deduplication method, we follow prior studies and use normalized whole-package equality through three steps \cite{ain2019systematic, huang2024spiderscan}:
(1) \textbf{Package reduction}: we only consider JS/TS files, shell scripts, and \texttt{package.json} fields for each package.
(2) \textbf{Type-2 normalization}: JS/TS files are then parsed into ASTs, and normalized by renaming local bindings according to scope and declaration order. Script files are normalized through whitespace normalization.
(3) \textbf{Signature matching}: each normalized file is hashed, and the package signature is built from the sorted sequence of relative file paths and file hashes. 
Two packages are treated as Type-2 duplicates only when these signatures are identical, i.e., when they share the same normalized file-path set and every corresponding file is identical after Type-2 normalization.

\subsection{Results}
As shown in Table \ref{tab:deplicate}, semantic duplication is pervasive across all analyzed datasets under the Type-3 criterion. In extreme cases, such as BKC, more than 80\% of the original samples are merged, leaving only 350 behaviorally unique packages out of 2,137. This phenomenon is not limited to BKC: across the remaining datasets, we observe consistently high duplication rates, with most datasets exhibiting Type-3 duplication rates above 50\%. These results indicate that the effective size of many NPM malicious-package datasets is substantially smaller than their nominal size.

For comparison, Table \ref{tab:deplicate} also reports a stricter package-level Type-2 baseline.
As expected, Type-2 deduplication yields lower duplication rates than Type-3 in every dataset, because it captures stricter forms of package-level equivalence. The gap between Type-2 and Type-3 shows that a non-trivial fraction of duplicated samples are not exact or near-exact copies but lightweight variants that preserve the same malicious behavior while differing in superficial implementation details.
Thus, semantic redundancy is both widespread and sensitive to the chosen granularity of code clone detection. However, existing studies primarily rely on Type-2 code deduplication, which can severely misestimate dataset redundancy and behavioral diversity, because numerous behaviorally identical Type-3 variants are still treated as independent samples. Nevertheless, Type-2 still reveals substantial redundancy in several datasets, especially \textsc{BKC}, \textsc{MalGraph}, and \textsc{MalwareBench}.

If redundancy is measured only with exact or Type-2-style deduplication, the remaining Type-3 variants may still be counted as independent samples even though they expose nearly identical malicious behaviors to detection approaches. Consequently, the severity of dataset redundancy can be substantially underestimated, and evaluations built on such partially deduplicated datasets may still contain repeated attack templates across training and testing splits. In this sense, Type-2 deduplication is useful as a conservative lower bound, but it is insufficient for estimating the effective behavioral diversity of malicious-package datasets.

\begin{table}[h]
\centering
\caption{Duplication rate of collected datasets}
\label{tab:deplicate}
\setlength{\tabcolsep}{3pt}
\renewcommand{\arraystretch}{1.05}
\begin{tabular}{cccccc}
\toprule
Dataset Name & \#Before & \#After (Type-3) & Rate (Type-3) & \#After (Type-2) & Rate (Type-2) \\
\midrule
\textsc{BKC} & 2{,}137 & 350 & 83.6\% & 463 & 78.3\% \\
\textsc{Maloss} & 578 & 381 & 34.1\% & 458 & 20.8\% \\
\textsc{MalGraph} & 3{,}965 & 1{,}042 & 73.7\% & 1{,}208 & 69.5\% \\
\textsc{MalwareBench} & 4{,}303 & 1{,}600 & 62.8\% & 2{,}272 & 47.2\% \\
\textsc{MalnpmDB} & 3{,}258 & 1{,}629 & 50.0\% & 3{,}155 & 3.2\% \\
\textsc{Datadog} & 5{,}593 & 1{,}768 & 68.4\% & 5{,}361 & 4.1\% \\
\textsc{OSCAR} & 500 & 254 & 49.1\% & 385 & 23.0\% \\
\bottomrule
\end{tabular}
\end{table}

Our manual investigation finds that semantic duplication in NPM datasets mainly stems from two attacker strategies.
First, a significant portion of redundancy arises from \textit{package-level duplication}.
In these cases, attackers clone an entire benign package or a previously successful malicious package, altering only metadata such as package name and version to deceive users.
Second, we observe widespread \textit{file-level logic reuse}.
In these cases, different malicious packages with different functional codebases share near-identical malicious injection scripts. Such variants preserve the same API usage patterns and execution semantics, making them behaviorally equivalent from a detection perspective despite appearing distinct at the package level.
For detection models, this means that repeated malicious templates can inflate the apparent diversity of a dataset and encourage overfitting to reused payload patterns rather than generalizable malicious behavior.

\begin{summarybox}
\noindent\textbf{Summary for RQ1:}
We find that the seven widely used NPM malicious-code datasets exhibit severe semantic duplication: under the Type-3 criterion, 65.5\% of samples on average are lightweight variants of the same underlying attack behaviors. The comparison with a stricter Type-2 baseline shows that exact or near-exact deduplication underestimates this redundancy, because many variants differ only in superficial implementation details while preserving the same detection approach visible behavior. This redundancy substantially reduces effective behavioral diversity and creates a high risk of inflated evaluation results in malicious-code detection.
\end{summarybox}

\section{RQ2: How diverse are the attack types represented in current datasets?} \label{sec:rq2}

Understanding the distribution of attack types in datasets is critical for evaluating the generalizability and robustness of malicious code detection approaches. %

\subsection{Method}
Existing NPM malicious code datasets typically lack complete attack-type labels, which severely limits the analysis of attack-type diversity and benchmark coverage.
Among the seven datasets collected in this study, only BKC \cite{ohm2020backstabber} provides partial attack-type annotations. To enable systematic analysis, we perform attack-type annotation on five representative datasets: BKC \cite{ohm2020backstabber}, Maloss \cite{duan2021measuring}, Datadog \cite{OpenSourceDatasetMaliciousSoftwarePackages}, OSCAR \cite{zheng2024towards}, MalGraph \cite{zhou2025analysis}.
BKC and Maloss are among the most widely used benchmarks in prior studies, such as \cite{sejfia2022practical, huang2024spiderscan, zhang2025killing}, and several later datasets are largely derived from them \cite{zahan2024malwarebench, wang2025malpacdetector, zhou2025analysis}. Datadog and OSCAR are included for their distinct industrial origins. Additionally, we include MalGraph as a representative recent dataset that was explicitly curated and refined to improve dataset quality.
The remaining two datasets, i.e., \cite{zahan2024malwarebench, wang2025malpacdetector}, are not annotated because they are largely constructed from the existing dataset \cite{ohm2020backstabber}. %

We designed a capability-oriented attack taxonomy consisting of five high-level categories for annotation: \textsc{DATA\_\allowbreak STEALER}, \textsc{TRACKER\_\allowbreak SPYWARE}, \textsc{BACKDOOR\_\allowbreak CONTROL}, \textsc{SYSTEM\_\allowbreak TAMPERER}, and \textsc{RESOURCE\_\allowbreak ABUSER}.
This taxonomy is derived from the attack categorizations used in prior NPM and PyPI\footnote{\url{https://pypi.org/}} security studies \cite{huang2024spiderscan,zahan2024leveraging,zhou2025analysis,ladisa2022taxonomy}. Specifically, we merge fine-grained or implementation-specific behaviors from Zhou et al. \cite{zhou2025analysis} (e.g., DNS tunneling, webhook abuse, C2 beacons, credential collection) into higher-level capability classes that capture their underlying security impact.
Our categories are designed to be sufficiently coarse-grained to enable reliable annotation and statistical analysis, largely orthogonal at the capability level, and expressive enough to cover the dominant malicious behaviors observed in practice. 

We adopt a human-in-the-loop annotation process \cite{mosqueira2023human}. We first use an LLM (i.e., gpt-5.4-mini)\footnote{\url{https://platform.openai.com/docs/models/gpt-5.4-mini-2026-03-17}} to generate candidate attack-type labels based on static package metadata and source code for the BKC dataset. The prompt used for LLM annotation can be found in the online appendix \cite{online_appendix}. Then, the first two authors independently annotate 350 samples from BKC. The inter-annotator agreement is 0.76, with a Cohen's Kappa \cite{mchugh2012interrater} of 0.64, indicating substantial agreement. All inconsistent cases are resolved by introducing a third author as a referee. When comparing the annotated results with the LLM output, 85.79\% of the LLM-generated labels are judged reasonable by both reviewers. We therefore use the same taxonomy and prompting procedure to annotate the remaining datasets. All analyses are performed on semantically deduplicated samples as described in Section \ref{sec:rq1}.

\subsection{Results}
Table \ref{tab:attack_type_distribution} shows that attack-type distributions remain highly skewed even after semantic deduplication. In \textsc{BKC}, \textsc{Maloss}, and \textsc{Datadog}, \textsc{DATA\_STEALER} and \textsc{TRACKER\_SPYWARE} have the dominant shares, %
jointly accounting for 51.9\%, 66.5\%, and 87.1\%, respectively. The two more recent datasets, \textsc{MalGraph} and \textsc{OSCAR}, provide relatively broader coverage: \textsc{MalGraph} assigns 23.8\% of samples to \textsc{BACKDOOR\_CONTROL}, 14.0\% to \textsc{SYSTEM\_TAMPERER}, and 4.7\% to \textsc{RESOURCE\_ABUSER}, while \textsc{OSCAR} contains smaller but non-negligible support for these categories at 13.9\%, 5.8\%, and 1.7\%, respectively. Nevertheless, rare and operationally distinct types remain underrepresented overall, especially \textsc{RESOURCE\_ABUSER}, which never exceeds 5\% in any dataset. This indicates that the lack of attack-type diversity is not merely an artifact of individual datasets, but a systematic characteristic shared by existing NPM malicious-code benchmarks.

We do not interpret these proportions as a direct estimate of ecosystem-wide attack prevalence. Rather, they characterize which malicious types are made visible by current benchmarks. 
Moreover, the inheritance among existing datasets amplifies dominant attack patterns while failing to introduce new samples for rarer behaviors, further reinforcing their scarcity across benchmarks \cite{borza2024dataset}.

\begin{table}[h]
\centering
\caption{Attack-type distribution in deduplicated datasets}
\label{tab:attack_type_distribution}
\setlength{\tabcolsep}{1.5pt}
\renewcommand{\arraystretch}{1.15}

\begin{tabular*}{\textwidth}{@{\extracolsep{\fill}}lrrrrr}
\toprule
Attack Type
& \textsc{BKC}
& \textsc{Maloss}
& \textsc{Datadog}
& \textsc{MalGraph}
& \textsc{OSCAR} \\
\midrule
\textsc{DATA\_STEALER}     & 178 (30.8\%) & 230 (40.9\%) & 3{,}816 (45.0\%) & 431 (23.4\%) & 127 (30.9\%) \\
\textsc{BACKDOOR\_CONTROL} & 113 (19.6\%) & 93 (16.5\%) & 639 (7.5\%) & 438 (23.8\%) & 57 (13.9\%) \\
\textsc{TRACKER\_SPYWARE}  & 122 (21.1\%) & 144 (25.6\%) & 3{,}571 (42.1\%) & 397 (21.6\%) & 128 (31.1\%) \\
\textsc{SYSTEM\_TAMPERER}  & 93 (16.1\%) & 44 (7.8\%) & 279 (3.3\%) & 257 (14.0\%) & 24 (5.8\%) \\
\textsc{RESOURCE\_ABUSER}  & 1 (0.2\%) & 6 (1.1\%) & 28 (0.3\%) & 86 (4.7\%) & 7 (1.7\%) \\
\textsc{Benign / No Evidence} & 70 (12.1\%) & 45 (8.0\%) & 147 (1.7\%) & 229 (12.5\%) & 68 (16.5\%) \\
\bottomrule
\end{tabular*}
\vspace{2pt}
\parbox{\textwidth}{\scriptsize Multi-label malicious samples contribute one support count to each assigned attack type.}
\end{table}

In addition to skewed attack-type distributions, a non-negligible fraction of samples are labeled as \textsc{Benign / No Evidence}.
Our manual inspection suggests that these cases mainly arise from incomplete artifacts, as well as package inconsistencies where the \textit{collected package does not exhibit any observable malicious behavior}.
A representative example is the package \texttt{antd-cloud}\footnote{\url{https://github.com/advisories/GHSA-j4vm-hg8g-g9qv}}, which is labeled as malicious at the advisory level but appears only in a benign form across all analyzed datasets.
This case illustrates how version-level incompleteness and dataset inheritance can introduce semantically ambiguous or weakly supported samples, which further distort attack-type and bias downstream evaluation.

\begin{summarybox}
\noindent\textbf{Summary for RQ2.}
Attack-type distributions in existing NPM malicious code datasets are highly skewed and exhibit strong convergence across datasets.
\textsc{DATA\_STEALER} and \textsc{TRACKER\_SPYWARE} consistently dominate, together accounting for over 70\%--85\% of observed malicious types.
In contrast, \textsc{SYSTEM\_TAMPERER} remain extremely rare in all datasets, each contributing less than 5\% and often below 1\% of annotated behaviors.
This systematic imbalance, together with the presence of benign or semantically ambiguous samples, substantially limits the effective behavioral diversity of current datasets.
\end{summarybox}

\section{RQ3: How complex and stealthy are the malicious behaviors captured in these datasets?} \label{sec:rq3}
Evaluating the complexity and stealthiness of malicious behaviors in datasets is critical because detection performance may be overestimated when datasets predominantly consist of simple, explicitly triggered behaviors.

\subsection{Method}

Our analysis focuses on the same datasets used in RQ2 because their attack files have been carefully annotated. This restriction is necessary because our analysis targets the actual malicious files within each package. Without file-level annotations, it is impossible to accurately identify which files implement malicious behaviors.

All analyses are conducted on semantically deduplicated samples, as described in Section \ref{sec:rq1}. Rather than equating ``more code'' with ``more sophisticated attacks,'' we operationalize complexity in terms of the work required for static analysis and detection. To characterize how difficult current benchmarks are for detection approaches, we treat complexity as a set of relative complexity proxies rather than as an absolute measure of attacker sophistication. Specifically, we extend the complexity evaluation method proposed by Guo et al. \cite{guo2023empirical} and analyze malicious samples along three dimensions: (1) \textit{visibility} of malicious behavior, (2) \textit{implementation complexity} required to realize that behavior, and (3) \textit{distinguishability} from benign packages using coarse structural cues. 

\textit{Visibility of malicious behavior} refers to how easily the malicious behavior can be surfaced during routine package inspection. A sample is operationally easier when the payload is activated early, placed near obvious entry points, and directly invokes sensitive APIs. We measure visibility using three indicators:
\begin{enumerate}
    \item \textbf{Install-time execution}: whether the attack is executed during package installation. We compute this as a binary indicator from the annotated trigger type, assigning 1 when the trigger is labeled as install-time and 0 otherwise. This reflects temporal visibility: install hooks are commonly treated as inspection and detection surfaces, so attacks that are triggered at install time are typically easier to expose than those waiting for runtime conditions or user interaction \cite{wyss2022wolf, garrett2019detecting, liang2026emphunter}.
    \item \textbf{Malicious path depth}: the average depth of malicious files relative to the package root. We compute each malicious file's depth as the number of directory levels between the package root and the file, then average this value over all annotated malicious files in the sample. This reflects spatial visibility: payloads buried deeper in nested directories or helper modules require more navigation and cross-file tracing than payloads placed in top-level entry points.
    \item \textbf{Suspicious API calls}: the total number of suspicious API invocations, where suspicious APIs are defined following Wang et al. \cite{wang2025malpacdetector}.
   We compute this by resolving the annotated malicious files, stripping comments, and counting source lines that match suspicious API patterns related to file access, networking, process execution, system information, dynamic execution, and encoding or cryptographic operations. 
    This does not mean that ``more calls'' automatically imply a more sophisticated attack; rather, it approximates how much maliciously relevant behavior is explicitly observable in the code and whether that behavior is concentrated in a few obvious operations or dispersed across many sensitive actions.
\end{enumerate}

\textit{Implementation complexity} refers to how much code must be analyzed to understand the malicious behavior. The goal is not to reward code scale, but to capture whether the attack logic is concentrated in a small, linear payload or distributed across multiple files, directories, and branches. We use three metrics:
 \begin{enumerate}
    \item \textbf{Malicious code size}: the total number of lines of malicious code.
    We compute this as the number of non-empty lines in the resolved malicious files, with \texttt{package.json} included when present to account for install-script logic. 
    We use this only as a scope indicator for the amount of malicious logic that must be examined, not as a direct synonym for attack sophistication.
    \item \textbf{Directory dispersion}: the number of distinct directories containing malicious files. 
    We compute this by resolving annotated malicious files to package-relative paths and counting the unique parent directories that contain them. 
    This reflects whether the attack is localized or interwoven with the broader package structure, which affects how much cross-file reasoning is needed.
    \item \textbf{Control-flow constructs}: the total number of control-flow constructs in malicious code.
    We compute this by counting matches for branch, loop, exception-handling, and ternary constructs in comment-stripped malicious files.
    This approximates branching, staging, and environment-dependent execution paths that complicate static reasoning about when and how the attack fires.
\end{enumerate}

\textit{Distinguishability from benign packages} refers to whether a package already looks anomalous before any fine-grained semantic analysis. These metrics are included because detection approaches may perform well simply by spotting packages that are obviously unlike normal NPM software, which lowers effective detection complexity even if the malicious payload itself is complex.

We compare the malicious datasets against two benign reference sets: the \textsc{NPM Top 10K}, i.e., the top 10,000 most downloaded NPM packages, and \textsc{New}, i.e., the packages newly uploaded to NPM in October 2025. The choice of benign samples is crucial for ensuring a representative and balanced comparison. The NPM Top 10K set consists of widely used and highly downloaded packages, representing common and mature development practices, and thus serves as a strong baseline for typical benign behavior. In contrast, the New set captures a broader diversity of recent development styles and package types, including packages that may not yet be popular but reflect emerging or experimental practices. Together, these two sets provide a more comprehensive view of benign package characteristics, enabling a more reliable assessment of how malicious packages differ from benign ones. In this dimension, three package-level metrics are used to evaluate:

\begin{enumerate}
    \item \textbf{Package size}: the total size of the package in bytes. 
    We compute this as the sum of file sizes over all files in the extracted package directory.
    Extremely small, payload-only packages are often easier to separate from benign software than injected attacks hidden inside large legitimate codebases.
    \item \textbf{Number of JavaScript files}: the distinct number of JS or TS source files. 
    We compute this by recursively counting files whose extensions are \texttt{.js}, \texttt{.jsx}, \texttt{.mjs}, \texttt{.cjs}, or \texttt{.ts}.
    A tiny file set can make malicious packages easier to isolate with coarse heuristics, whereas larger packages may provide more benign-looking cover.
    \item \textbf{Code entropy}: measured using Shannon entropy over concatenated JS/TS source text and package.json metadata \cite{cholewa2017shannon}. 
    We compute this over the concatenation of all JS/TS source text and the \texttt{package.json} text, using character-frequency Shannon entropy.
    This acts as a proxy for unusual lexical patterns such as encoded strings, compressed payloads, or generated-looking code, which may increase or decrease separability from benign packages depending on the baseline.
\end{enumerate}
Taken together, these metrics correspond to three distinct sources of detection complexity. Visibility metrics capture whether the attack is immediately surfaced during routine inspections. Implementation complexity metrics capture how much dispersed logic and branching structure must be analyzed. Benign distinguishability metrics capture whether a package already stands out from benign baselines before deeper analysis. Accordingly, the RQ3 metrics are %
mainly aimed at capturing the \emph{complexity characteristics} and \emph{relative detection-complexity proxies} for benchmarked detection, rather than a universal definition of malware sophistication. 

\subsection{Results}
We calculate nine metrics to evaluate how the three dimensions behave in the malicious samples. %
The results are reported in the dataset's granularity.

\subsubsection{Visibility of malicious behavior}
\begin{figure}[h]
    \centering
    \includegraphics[width=1\linewidth]{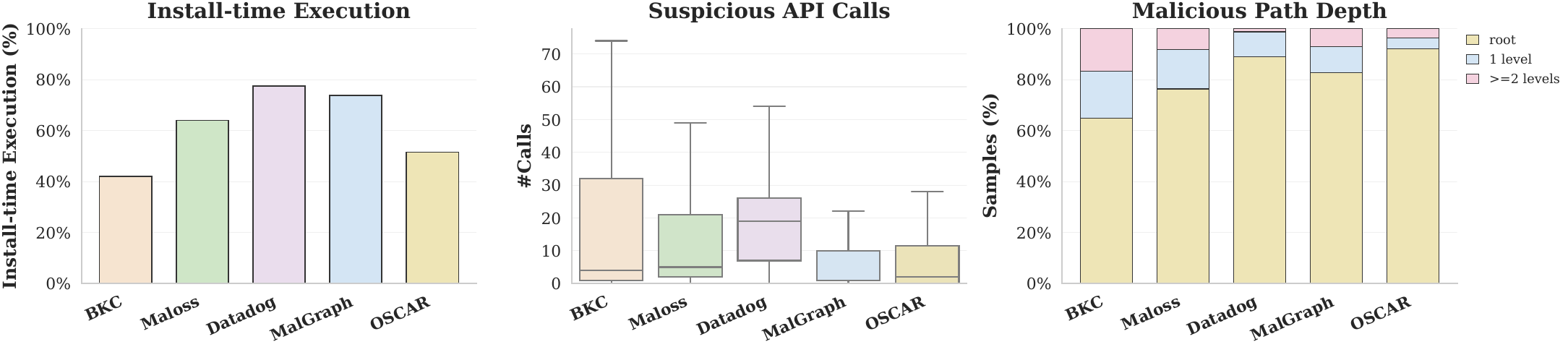}
    \caption{Visibility of malicious behavior metrics of malicious samples}
    \label{fig:rq3_dim1}
\end{figure}

Figure \ref{fig:rq3_dim1} summarizes the exposure characteristics of malicious samples. It is important that all figures are clipped at the 99th percentile to mitigate the influence of outliers. Across all analyzed datasets, malicious behaviors are predominantly triggered in an explicit and immediately observable manner. In particular, over 70\% of malicious samples rely on NPM lifecycle scripts to execute their code, most commonly the \texttt{preinstall} and \texttt{postinstall} hooks.

Besides, we observe that malicious samples typically invoke a non-trivial number of security-relevant APIs, such as filesystem access, process execution, and network-related functions.
In particular, samples from BKC exhibit a markedly heavy-tailed distribution: while the median number of suspicious API calls remains relatively low, a small fraction of packages invoke hundreds or even thousands of such calls.

In addition to temporal and behavioral exposure, malicious code is also spatially easy to locate.
The median directory depth of malicious files is in the package root, and the majority of malicious payloads reside in one or two files co-located with entry-point scripts. This shallow placement significantly reduces the effort required to observe malicious behavior once the package is installed.

Together, these results indicate that existing datasets are dominated by attacks whose execution paths are short, unconditional, and immediately activated upon installation. Such behaviors are trivially observable and require neither user interaction nor complex execution contexts, suggesting that current benchmarks underrepresent delayed, conditionally triggered, or deeply embedded supply-chain attacks.

\subsubsection{Implementation complexity}

\begin{figure}[h]
    \centering
    \includegraphics[width=1\linewidth]{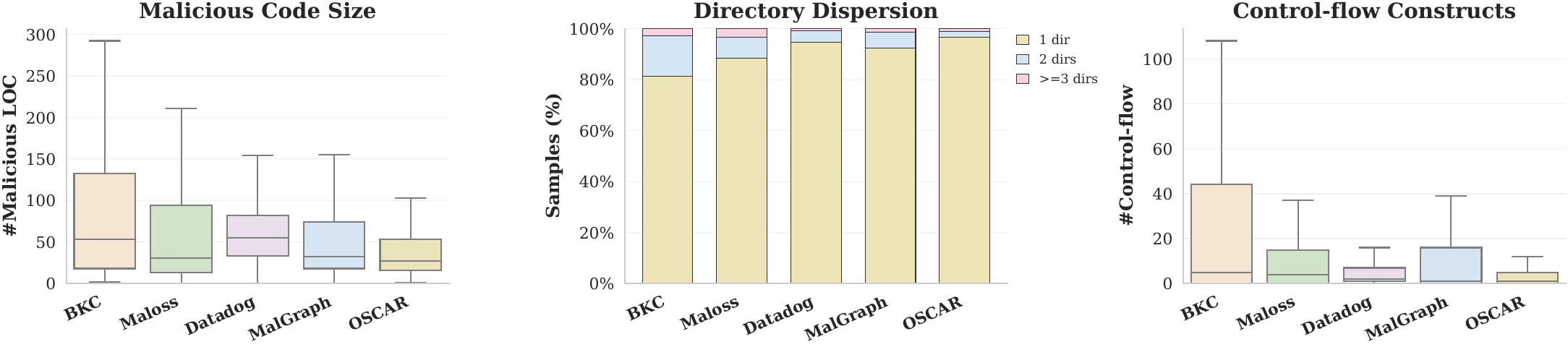}
    \caption{Implementation complexity metrics of malicious samples}
    \label{fig:rq3_dim2}
\end{figure}

Figure \ref{fig:rq3_dim2} shows the complexity distribution of malicious implementations in existing datasets. Prior studies have shown that the NPM ecosystem contains many small or trivial packages; programs ranging from tens to hundreds of lines of code are typically considered lightweight utilities \cite{abdalkareem2017developers}. In our dataset, the median total malicious source code length is less than 100 lines, malicious files are usually concentrated within a single directory or a shallow directory hierarchy, and the control flow structure remains limited.
Thus, an analyst or detection approach often needs to reconstruct only a small and localized execution scope before reaching the malicious action, especially in an LLM detection scenario. Compared with attacks where a small payload is hidden inside a larger benign codebase or activated through deeper contextual paths, these benchmark samples expose malicious behavior with limited dispersion, limited path depth, and limited control-flow complexity.
Overall, these results indicate that existing datasets predominantly capture operationally simple attack implementations with limited structural and behavioral complexity.

\subsubsection{Distinguishability from benign packages}

\begin{figure}[h]
    \centering
    \includegraphics[width=1\linewidth]{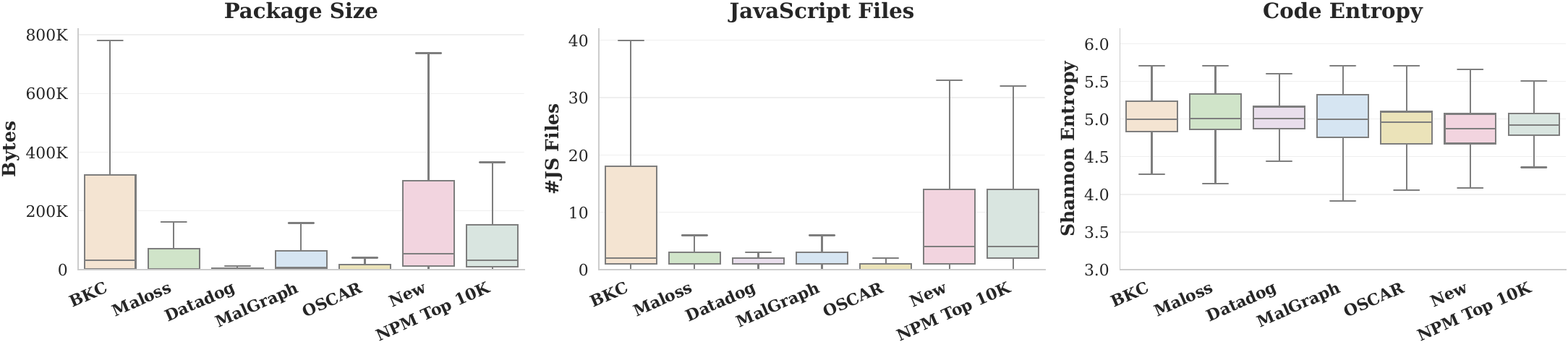}
    \caption{Distinguishability metrics of malicious and benign samples}
    \label{fig:rq3_dim3}
\end{figure}

Figure \ref{fig:rq3_dim3} compares three features of malicious samples against two benign reference sets.
Across the structural metrics, malicious packages are markedly smaller and less feature-rich than benign ones. The median package size of deduplicated malicious samples is below 5 KB, whereas benign packages are approximately 33 KB in the \texttt{NPM Top 10K} set and exceed 50 KB among newly uploaded packages, and the median malicious package contains only two JS/TS files, compared to four files in the \texttt{NPM Top 10K} benign set. 
Besides, the entropy distributions of malicious packages largely overlap with those of benign reference sets. Across all datasets, median entropy values cluster around 4.8-5.1 bits, with no substantial separation between malicious and benign packages.

BKC exhibits noticeably different characteristics from the other datasets, especially in the form of a much heavier tail in complexity-related metrics. After a closer look, we find that while many BKC samples are small and simple, a small number of package families contain unusually large bundled codebases, republished benign libraries, or complete typosquatting payloads, which substantially increase metrics such as malicious LOC, control-flow constructs, suspicious API calls, and package size. This difference is likely related to how the dataset was constructed. Unlike more recent detection approach- or monitoring-driven datasets, BKC is an early incident-oriented collection built from publicly known supply-chain attacks. Such a collection process tends to favor attacks that were reported, preserved, and recoverable, including high-impact campaigns and compromised or repackaged libraries. As a result, BKC should not be interpreted as simply representing a more complex malicious npm ecosystem; rather, its long-tailed distribution reflects both real attack diversity and the selection bias introduced by its dataset construction methodology.

Notably, the extreme tail at the 90th percentile, where malicious packages exceed benign ones by more than an order of magnitude in both size and file count. It is almost entirely driven by samples from BKC.
In contrast, malicious packages in Maloss and Datadog remain consistently small and simple across the entire distribution, with both code size and file count tightly concentrated at low values.
This discrepancy reflects the presence of a small number of unusually large and complex packages in BKC, rather than a general trend across malicious datasets.
As a result, apparent high-complexity malicious samples are rare and dataset-specific, reinforcing that existing benchmarks predominantly represent low-effort attacks.
This indicates that malicious samples in existing datasets tend not to mimic realistic benign packages and are easily separable using simple heuristics.

This results in a fundamental limitation.
In real-world attacks, such as \textit{event-stream}\footnote{\url{https://blog.npmjs.org/post/180565383195/details-about-the-event-stream-incident}} or \textit{ua-parser-js}\footnote{\url{https://nvd.nist.gov/vuln/detail/CVE-2021-4229}}, malicious code may consist of a small, carefully hidden snippet injected into a large codebase \cite{ohm2020backstabber, arvanitis2022systematic}.
In contrast, many samples in existing datasets resemble standalone proof-of-concept (PoC) payloads \cite{Yasar2024PoCExploit}, where the entire package is purpose-built to execute malicious logic. For example, a package named \texttt{a-function@99.10.13}, whose source code can be found in online appendix \cite{online_appendix}, %
defines a \texttt{preinstall} script that directly executes its malicious logic during installation.
The payload collects system identifiers (e.g., hostname, username, and IP addresses) and exfiltrates them to a remote server via DNS and HTTPS requests. The malicious behavior is implemented in a single file, uses straightforward API calls, exhibits limited control-flow complexity, and does not require environment detection. 
This example illustrates the characteristics of samples in existing datasets: the malicious behavior is explicitly triggered, and the implementation is relatively simple. Such PoC-style samples are not representative of real-world, sophisticated attacks, as they are shallow in terms of both complexity and code structure. While they serve to demonstrate baseline detection types, they offer limited insights into the performance of detection methods against more complex and well-camouflaged supply-chain threats, where behaviors are delayed, hidden, or triggered conditionally.

\begin{summarybox}
\noindent\textbf{Summary for RQ3.}
Existing benchmarks are dominated by samples with low complexity: malicious behavior is usually visible at install time, concentrated near top-level package locations, and implemented with limited dispersed logic. Compared to benign packages, malicious samples also remain structurally conspicuous, which reduces the need for deeper semantic discrimination and makes the detection easier than in realistic injected-attack scenarios.
\end{summarybox}

\section{RQ4: How do dataset curation choices affect the evaluation outcomes of detection approaches?}
\label{sec:rq4}

Although prior work frequently reports strong performance on publicly available datasets, the results from Section \ref{sec:rq1} to Section \ref{sec:rq3} suggest that these datasets are heavily confounded by duplication, attack-type skew, and limited complexity. RQ4 investigates whether and how dataset curation choices systematically influence the reported effectiveness of NPM malicious code detection approaches. %

\subsection{Dataset Construction}
\label{subsec:rq4_dataset}

To enable a principled analysis, we constructed a curated dataset. 
Firstly, for the benign samples, we randomly sample 2{,}000 packages from the top 10{,}000 most downloaded NPM packages across all experiments, following common practice \cite{ohm2022feasibility, huang2024donapi, wang2025malpacdetector}. This selection provides a diverse and representative approximation of typical benign NPM packages, covering a wide range of package sizes, structures, and use cases. 

\begin{figure}[h]
    \centering
    \includegraphics[width=1.\linewidth]{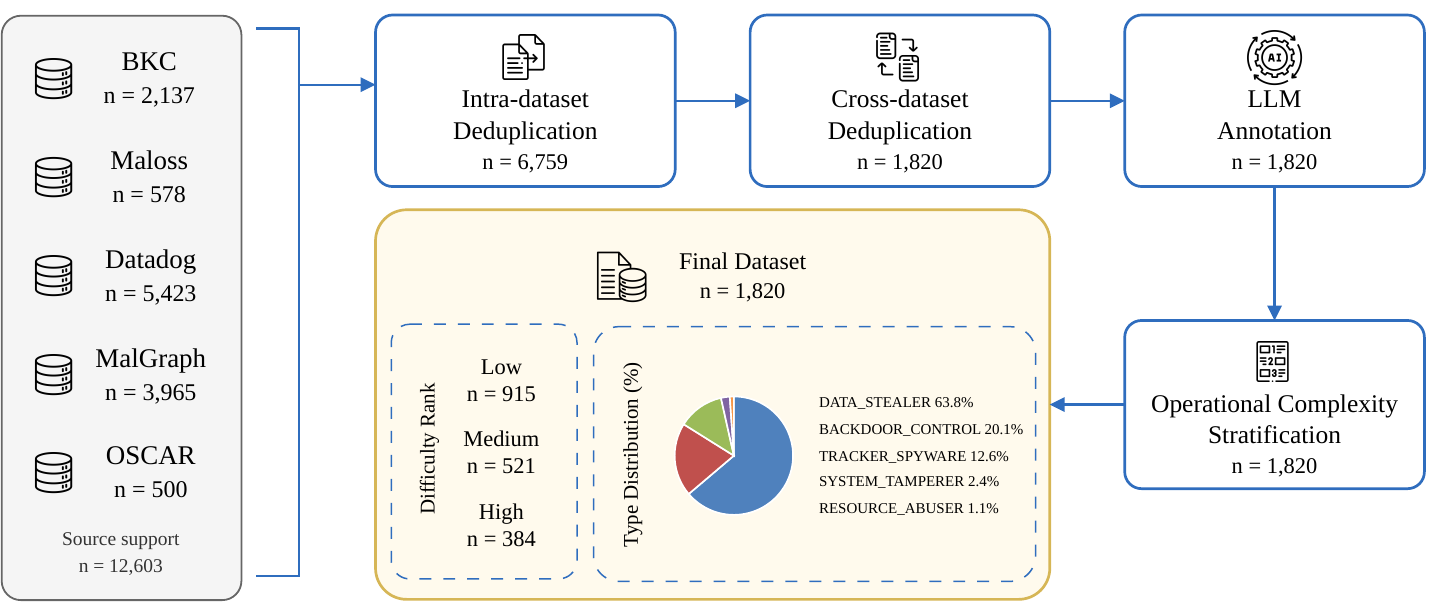}
    \caption{Dataset construction workflow}
    \label{fig:dataset_workflow}
\end{figure}

Additionally, the construction workflow of malicious samples is demonstrated in Figure \ref{fig:dataset_workflow}. Specifically, we build the curated dataset from the same five sources analyzed in RQ1, RQ2, and RQ3, i.e., BKC, Maloss, Datadog, MalGraph, and OSCAR. All of the datasets have 12{,}603 malicious samples. We first perform intra-dataset deduplication within each source, reducing the number of samples to 6{,}759. We then apply a cross-dataset semantic deduplication, which collapses overlapping or semantically equivalent attacks across sources into 3{,}538 deduplicated samples. These two deduplication steps reuse the type-3 deduplication procedure described in Section \ref{sec:rq1}. We then run the LLM annotation pipeline from Section \ref{sec:rq2} on these samples to annotate ground truth.
As a result, we annotated 1,255 obfuscated packages, 448 benign-or-no-evidence packages, and 12 additional incomplete records were excluded, leaving 1,823 samples.
As for the obfuscated samples, Most existing approaches either exclude obfuscated samples or evaluate them separately \cite{wang2025malpacdetector, zahan2024leveraging, huang2024spiderscan, ohm2022feasibility}. To preserve a fair experimental setting, we also exclude obfuscated samples\footnote{These samples are nevertheless retained as a separate subset in our released dataset to support future obfuscation-aware research.} from the main dataset used in RQ4 and focus on malicious behaviors that can be meaningfully analyzed at the source-code level. 
Finally, we compute the nine complexity metrics introduced in Section \ref{sec:rq3} for each sample.

To conduct the complexity-controlled experiment, we need to divide the malicious samples into low, medium, and high complexity groups.
We assign complexity labels with a data-driven multi-metric aggregation strategy \cite{diakoulaki1995determining},
which is a multi-criteria decision-making method that assigns greater weight to metrics that vary strongly across samples and provide information not already captured by other metrics. It is commonly used in the field of software engineering \cite{miyashita2026multi, ouyang2026engineering}. Specifically, we first fit the complexity metrics on the deduplicated malicious samples from all five source datasets. To prevent a large source from dominating the scale, each source dataset receives the same total mass when fitting normalization bounds, CRITIC weights, and percentile thresholds. For heavy-tailed count metrics, including suspicious API calls, malicious LOC, directory dispersion, control-flow constructs, package size, and JS file count, we apply $\log(1+x)$ before normalization. We then normalize each metric with source-balanced 1st and 99th percentile bounds and clip the normalized values to $[0,1]$. For install-time execution, the normalized value is reversed so that larger normalized values consistently indicate greater relative complexity. Finally, we assign low, medium, and high complexity labels using the source-balanced 33rd and 66th percentiles of $D(s)$ over the same reference pool. This label denotes a relative ordering of detection complexity under our static-analysis setting.

\subsection{Experimental Setup}

To evaluate the impact of dataset characteristics on detection performance, we evaluate four representative approaches: Cerebro \cite{zhang2025killing}, Amalfi \cite{sejfia2022practical}, MalPacDetector \cite{wang2025malpacdetector}, and SocketAI \cite{zahan2024leveraging}. The reasons lie in the fact that we aim to evaluate different detection rationales, such as metadata-driven, static-analysis-based, LLM-assisted, and LLM-oriented. And we selected the SOTA baseline for each detection rationale, rather than to exhaustively cover every recent detection approach.

\subsection{Effect of Semantic Deduplication on Detection Performance} \label{subsec:rq4_dedup}

The first experiment investigates how semantic duplication in malicious code datasets affects the reported performance of the reproduced detection approaches.

\begin{figure}[h]
    \centering
    \includegraphics[width=1\linewidth]{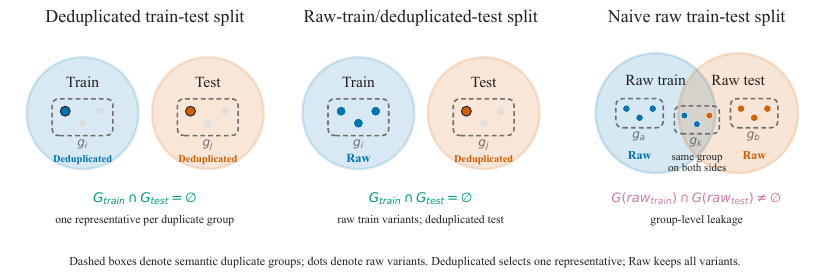}
    \caption{Deduplicated and raw train-test split settings}
    \label{fig:rq4_venn}
\end{figure}

Fig. \ref{fig:rq4_venn} demonstrates the three malicious split settings used in our experiments. Starting from the raw malicious corpus, we first merge semantically duplicated samples into duplicate groups, where samples in the same group correspond to raw variants of the same or highly similar malicious behavior. We then derive two dataset views from these groups. The deduplicated view keeps only one representative sample from each duplicate group, whereas the raw view preserves all raw variants in each group. The \emph{deduplicated train-test split} performs deduplications on both training and testing representatives, with train and test disjoint at the duplicate-group level. The \emph{raw-train/deduplicated-test split} follows the same group-aware constraint, but trains on all raw variants from the training groups while testing on deduplicated representatives from held-out groups. Therefore, these two group-aware splits avoid train-test leakage because no merged duplicate group appears on both sides. In contrast, the \emph{naive raw train-test split} adopts a random raw-vs-raw split at the individual sample level, where raw variants from the same duplicate group may be split across training and testing. This setting is what existing detection approaches adopt. These three settings allow us to distinguish strict deduplicated evaluation, raw-training-to-deduplicated-testing transfer, and a leakage-prone raw baseline.

Table \ref{tab:rq4_split_overview} reports the results under these three settings. Since \textsc{SocketAI} is training-free and does not use a train-test split, we do not report it in this experiment. The comparison between the deduplicated train-test split and the naive raw train-test split shows that leakage introduced by naive raw splitting can substantially inflate the reported results. Under the naive raw train-test split, malicious-class F1 rises from 93.8\% to 98.3\% for \textsc{Cerebro}, from 89.4\% to 97.1\% for \textsc{Amalfi}, and from 96.8\% to 98.8\% for \textsc{MalPacDetector}, relative to the deduplicated train-test split. This upward shift indicates that evaluations that directly split public datasets without semantic deduplication may overestimate detection approach effectiveness by allowing near-equivalent attack variants to appear in both training and testing. Importantly, this risk is not eliminated by exact or Type-2-style deduplication alone, because Type-3 semantic variants can still cross the train-test boundary and induce the same memorization effect. %

Comparing the deduplicated train-test split with the raw-train/deduplicated-test split, restoring raw variants only on the training side yields only modest changes for all three reproduced approaches. For \textsc{Cerebro}, malicious-class F1 changes from 93.8\% to 93.0\%; for \textsc{Amalfi}, it changes from 89.4\% to 89.2\%; and for \textsc{MalPacDetector}, it remains 96.8\%. This suggests that adding raw variants to the training set does not substantially change the evaluation outcome when the test set remains deduplicated and disjoint at the duplicate-group level. In other words, duplicate-aware testing, rather than the mere presence of raw variants in training, is the dominant constraint in this comparison.

\begin{table*}[ht]
\centering
\caption{Malicious-class results of detection approaches on different deduplication settings (Precision / Recall / F1 (\%))}
\label{tab:rq4_split_overview}
\setlength{\tabcolsep}{2pt}
\renewcommand{\arraystretch}{1.05}
\begin{tabular}{lccc}
\toprule
Model & \shortstack{Deduplicated\\train-test split} & \shortstack{Raw-train/\\deduplicated-test split} & \shortstack{Naive raw\\train-test split} \\
\midrule
\textsc{Cerebro} \cite{zhang2025killing} & 94.4 / 93.1 / 93.8 & 94.8 / 91.3 / 93.0 & 98.8 / 97.8 / 98.3 \\
\midrule
\textsc{Amalfi} \cite{sejfia2022practical} & 89.5 / 89.3 / 89.4 & 87.6 / 90.9 / 89.2 & 97.1 / 97.1 / 97.1 \\
\midrule
\textsc{MalPacDetector} \cite{wang2025malpacdetector} & 98.3 / 95.3 / 96.8 & 98.3 / 95.3 / 96.8 & 99.5 / 98.1 / 98.8 \\
\bottomrule
\end{tabular}
\end{table*}

Overall, these results show that semantic deduplication and split design materially affect reported detection performance. Group-aware evaluation in the deduplicated train-test and raw-train/deduplicated-test splits yields much more conservative estimates. In contrast, naive raw-to-raw evaluation can present a substantially more optimistic picture of detection approach effectiveness.

\subsection{Detection Performance across Different Malicious Types}
\label{subsec:rq4_types}

The second experiment examines how the performance of SOTA detection approaches varies across different malicious behavior types by comparing two settings: the random split uses a random train-test split, while in the type-stratified split packages are first grouped by their annotated malicious behavior type, and the train-test split is then performed within each type group so that each split preserves a comparable behavior-type distribution. These two settings allow us to examine whether detection approach performance is sensitive to the accidental type composition induced by random splitting. 
In this experiment, we are concerned about the ability of detection approaches across different malicious types; thus, we reproduce the recall of all of the approaches.
Because \textsc{SocketAI} is training-free, we report it once over all deduplicated malicious samples rather than separately under the random and type-stratified splits.

\begin{table}[h]
\centering
\caption{Recall of the detection approaches by malicious type}
\label{tab:rq4_type_split_overview}
\setlength{\tabcolsep}{1.5pt}
\renewcommand{\arraystretch}{1.08}
\begin{tabular}{l cc cc cc c}
\toprule
\multirow{2}{*}{Malicious Type} & \multicolumn{2}{c}{\textsc{Cerebro} \cite{zhang2025killing}} & \multicolumn{2}{c}{\textsc{Amalfi} \cite{sejfia2022practical}} & \multicolumn{2}{c}{\textsc{MalPacDetector} \cite{wang2025malpacdetector}} & \multicolumn{1}{c}{\textsc{SocketAI} \cite{zahan2024leveraging}} \\
\cmidrule(lr){2-3} \cmidrule(lr){4-5} \cmidrule(lr){6-7} \cmidrule(lr){8-8}
& \shortstack{Random} & \shortstack{Type-stratified} & \shortstack{Random} & \shortstack{Type-stratified} & \shortstack{Random} & \shortstack{Type-stratified} & All \\
\midrule
DATA\_STEALER     & 0.94 & 0.96 & 0.93 & 0.90 & 0.97 & 0.96 & 0.96 \\
BACKDOOR\_CONTROL & 0.82 & 0.89 & 0.71 & 0.77 & 0.91 & 0.92 & 0.84 \\
TRACKER\_SPYWARE  & 0.95 & 0.88 & 0.90 & 0.76 & 0.98 & 1.00 & 0.93 \\
SYSTEM\_TAMPERER  & 0.75 & 1.00 & 0.85 & 0.89 & 0.92 & 0.89 & 0.83 \\
RESOURCE\_ABUSER  & 1.00 & 1.00 & 0.80 & 0.75 & 1.00 & 1.00 & 1.00 \\
\bottomrule
\end{tabular}
\end{table}

Table \ref{tab:rq4_type_split_overview} reports malicious-type by malicious type, which provides a more informative view of detection approach capability than malicious-vs-benign performance alone.
The comparison shows that type stratification does not uniformly improve or degrade recall. Instead, it changes which type-specific failure modes become visible. For \textsc{Cerebro} and \textsc{Amalfi}, recall on \textsc{BACKDOOR\_CONTROL} and \textsc{SYSTEM\_TAMPERER} becomes higher under the type-stratified split, while recall on some dominant collection-oriented categories becomes lower. \textsc{MalPacDetector} is more stable across the two settings, but still exhibits small type-dependent changes. %
This shift implies that high aggregate malicious detection performance on naturally skewed datasets should not be interpreted as broad attack coverage. A detection approach may perform well because it captures the most common and stereotyped behaviors, while still being less reliable on rarer types.

The comparison also reveals detection approach specific sensitivity. \textsc{MalPacDetector} is the most stable across the two type-aware deduplicated settings, whereas \textsc{Amalfi} is more sensitive to attack type, particularly for behaviors that are less directly captured by metadata-level indicators.
As for \textsc{RESOURCE\_ABUSER}, with only 20 samples in the curated dataset. We manually inspected all these samples and found that they follow a highly similar mining-script pattern with similar trigger behavior. The high recall on this category should therefore be interpreted cautiously, for it reflects the homogeneity of the available samples rather than strong evidence that the reproduced approaches broadly cover all forms of resource abuse.

These results reinforce the finding from Section \ref{sec:rq2} that the ability of approaches is heavily shaped by the most common malicious types. When datasets are dominated by data stealing and tracking behaviors, weaknesses in rare but security-relevant types can be hidden in the overall score.

\subsection{Detection Performance across Different Complexity Levels}
\label{subsec:rq4_complexity}

The third experiment examines how the effectiveness of detection approaches varies across malicious samples with different complexities.
We use the complexity-aware dataset from Section \ref{subsec:rq4_dataset}. Malicious samples are partitioned into Low, Medium, and High groups using the percentile thresholds.
Each reproduced approach is evaluated on these three groups independently. For the training-based approaches, we use a random train-test split and reports performance within each complexity group.

Table \ref{tab:complexity_rank} reports the precision, recall, and F1 of malicious class samples from the reproduced approaches across different complexity levels, malicious recall for \textsc{SocketAI}. Overall, we observe that detection performance degrades on high-complexity samples. Approaches such as \textsc{Amalfi} and \textsc{MalPacDetector} rely on features aggregated from the entire package or on surface-level indicators extracted from multiple files. When malicious behavior is less explicit, delayed, or interwoven with benign logic, these feature-based representations become noisier and less discriminative, resulting in the observed performance degradation on higher-complexity samples.
\textsc{SocketAI} also follows the expected downward trend, with full-batch recall decreasing from 98.4\% on low-complexity groups to 79.1\% on high-complexity groups.
Further, by comparing the recall for low-complexity samples with that for the overall dataset, we observed that an overly optimistic view of performance on low-complexity samples can lead to an underestimation of the decline in performance of these detection approaches on high-complexity samples.

\begin{table}[h]
\centering
\caption{Results of the detection approaches for malicious cases with different complexities (Precision / Recall / F1 (\%))}
\label{tab:complexity_rank}
\setlength{\tabcolsep}{3pt}
\renewcommand{\arraystretch}{1.05}
\begin{tabular}{l l ccc c}
\toprule
\multirow{2}{*}{Model} & \multirow{2}{*}{Complexity Rank} &
\multicolumn{3}{c}{Complexity-random split} &
\multicolumn{1}{c}{Overall} \\
\cmidrule(lr){3-5}\cmidrule(lr){6-6}
& & mal-Precision & mal-Recall & mal-F1 & mal-Recall \\
\midrule
\multirow{3}{*}{\textsc{Cerebro \cite{zhang2025killing}}}
& Low    & 69.0 & 90.9 & 78.4 & \multirow{3}{*}{94.7} \\
& Medium & 92.4 & 99.1 & 95.7 & \\
& High   & 87.8 & 89.0 & 88.4 & \\
\midrule
\multirow{3}{*}{\textsc{Amalfi} \cite{sejfia2022practical}}
& Low    & 79.5 & 85.5 & 82.4 & \multirow{3}{*}{84.3} \\
& Medium & 76.3 & 87.3 & 81.4 & \\
& High   & 71.2 & 79.0 & 74.9 & \\
\midrule
\multirow{3}{*}{\textsc{MalPacDetector} \cite{wang2025malpacdetector}}
& Low    & 96.6 & 99.3 & 98.0 & \multirow{3}{*}{94.0} \\
& Medium & 95.9 & 100.0 & 97.9 & \\
& High   & 94.2 & 79.4 & 86.2 & \\
\midrule
\multirow{3}{*}{\textsc{SocketAI} \cite{zahan2024leveraging}}
& Low    & - & 98.4 & - & \multirow{3}{*}{93.1} \\
& Medium & - & 98.4 & - & \\
& High   & - & 79.1 & - & \\
\bottomrule
\end{tabular}
\end{table}

For \textsc{Cerebro}, recall drops in the high-complexity group. 
The principle of \textsc{Cerebro} is tracking the trigger chain originating from installation scripts, which can capture the primary malicious behavior without being substantially affected by the overall package size or the presence of multiple auxiliary files.
As shown in Section \ref{sec:rq3}, the majority of malicious samples in existing NPM benchmarks are triggered during the installation phase.
For these samples, malicious logic is typically centralized in \texttt{preinstall} or \texttt{postinstall} scripts, and the execution path is relatively explicit and short.
This design choice effectively mitigates one important source of complexity, namely the dispersion of malicious logic across multiple files or deeper runtime execution paths.
As a result, increases in our complexity score do not translate into a proportional increase in detection complexity for \textsc{Cerebro}, leading to relatively stable performance across complexity groups.

\begin{summarybox}
\noindent\textbf{Summary for RQ4.}
After controlling for the factors through semantic deduplication, attack-type–specific analysis, and complexity-level analysis, detection performance decreases and becomes markedly more sensitive to complexity, with performance gaps of up to \textbf{20\%} observed between low and high complexity samples.
These results demonstrate that common evaluation practices systematically overestimate detection effectiveness and that reliable assessment requires benchmarks with explicit control over redundancy, diversity, and detection complexity.
\end{summarybox}

\section{Discussion}
\label{sec:discussion}

In this section, we discuss the broader implications of our findings, reflect on their impact on future research in software supply chain security, and derive practical recommendations for constructing and evaluating malicious code datasets. We also discuss the threats to the validity of our study in this section.

\subsection{Implications}

\textit{Toward reliable and realistic dataset construction.}
Our findings collectively indicate that the reliability of current NPM malicious code datasets is undermined by three tightly coupled factors: semantic redundancy, attack-type imbalance, and a dominance of low-complexity malicious behaviors.
When lightweight variants of the same attack pattern recur, detection approach performance can be disproportionately affected by repeated attack families, especially for higher-capacity models.
This effect is further amplified when datasets are heavily skewed toward a small number of attack types, such as data stealing and tracking, allowing aggregate metrics to mask systematic weaknesses on rarer but equally critical behaviors, such as backdoor control or system tampering.
Finally, when datasets are dominated by explicitly triggered and structurally simple attacks, reported performance may substantially overestimate effectiveness against stealthy, delayed, or well-camouflaged supply-chain threats.

These observations suggest that benchmark construction should shift from collecting malicious samples to curating evaluation artifacts with explicit control objectives.
In particular, deduplication, attack-type composition, and behavioral complexity should be treated as configurable dataset properties rather than incidental outcomes of data collection.
Documented construction pipelines and intermediate artifacts are therefore essential, because they allow researchers to isolate how redundancy, diversity, and complexity affect detection approach performance.
Without such controls, high reported performance on widely reused public datasets should be interpreted as an upper bound under favorable conditions, rather than as a realistic estimate of generalization to real-world software supply-chain attacks.

\textit{Natural-distribution benchmarks and stress-test benchmarks serve different purposes.}
The skewed attack-type distributions observed in our study should not be interpreted as evidence that future datasets must always be balanced.
If the research goal is to estimate expected performance under the attacks most frequently captured by deployed collection pipelines, preserving the natural distribution is appropriate.
If the goal is to assess whether a detection approach covers the full range of malicious behaviors, however, a natural-distribution benchmark is insufficient on its own, because frequent data-stealing and tracking behaviors can dominate aggregate metrics.
We therefore recommend reporting both distribution-preserving results and disaggregated stress-test results whenever possible: the former measures prevalence-weighted performance, while the latter exposes robustness gaps on rare but security-relevant attack types.

\textit{Reconsidering detection approach performance under controlled dataset variants.}
Our findings suggest that detection approach performance should be interpreted together with the dataset conditions under which it is measured.
Strong aggregate results on semantically redundant, type-skewed, or low-complexity datasets do not necessarily imply robustness against more diverse and complex real-world attacks.
Future evaluations should therefore report performance across controlled dataset variants, including deduplicated subsets, attack-type-specific subsets, and high-complexity subsets, so that improvements can be distinguished from dataset-induced shortcuts.

\textit{A cautionary note for LLM-based detection approaches.}
Recent work has rapidly shifted toward LLM-based malicious package detection approaches, often motivated by their strong semantic modeling and apparent robustness.
Our findings suggest a cautionary interpretation of these results when evaluations rely on publicly available benchmarks with substantial semantic duplication.
In such settings, repeated attack families may confound apparent generalization, because strong performance can partly reflect repeated exposure to near-duplicated malicious logic rather than broad coverage of unseen behaviors.
This risk is particularly salient for high-capacity models, where the boundary between semantic generalization and dataset-induced shortcut learning is difficult to diagnose from aggregate metrics alone.
Without explicit controls for redundancy, attack-type coverage, and behavioral complexity, reported gains for LLM-based detection approaches may overstate real-world effectiveness, especially against rare or high-complexity attacks that are underrepresented in existing datasets.

\subsection{Threats to Validity}
\label{sec:threats_to_validity}

We now discuss threats to the validity of this study.

\textit{Internal Validity.}
One internal threat lies in the use of Type-3 clone detection as an operational proxy for semantic duplication. Although Type-3 clones often capture lightweight variants that preserve the same malicious behavior, the equivalence is not identical to semantic equivalence: some Type-3 clones may differ behaviorally, and some semantically equivalent attacks may not be detected as Type-3 clones.
We mitigate this threat by combining script-level and file-level similarity criteria and by manually validating representative duplicate groups, but the reported duplication rates should be interpreted as an operational estimate of semantic redundancy rather than a perfect semantic partition.

One threat to internal validity concerns the annotation of malicious attack types.
Attack-type labeling is inherently challenging, particularly for packages with ambiguous behavior or incomplete artifacts.
To mitigate this threat, we adopt a conservative, capability-oriented taxonomy and use LLMs only to generate initial label candidates. On BKC, these labels are independently validated by two authors, with disagreements resolved through manual inspection. For Maloss, Datadog, OSCAR, and MalGraph, we apply the same taxonomy and prompting procedure, but we do not claim a fully manual attack-type ground truth. Consequently, residual label noise would primarily affect the exact category proportions reported in RQ2 and the per-type slices in RQ4, whereas RQ1 deduplication and the metric extraction used for complexity scoring do not depend on attack-type labels.

Another internal threat relates to our measurement of complexity.
We operationalize relative detection complexity using multiple quantitative metrics and aggregate them into a relative complexity score.
Our goal is not to define an absolute notion of complexity but to enable controlled comparison across samples and dataset variants under an operational view.
The consistent trends observed across different metrics, datasets, and detection approaches suggest that our conclusions are robust to reasonable variations in metric design.

A further internal threat arises from the reproduction of existing detection approaches.
To minimize this risk, we closely follow original descriptions and public implementations and evaluate all approaches under identical training and validation protocols with shared benign reference sets.
The reproduced results are consistent with prior independent reproductions \cite{huang2024spiderscan}.

\textit{External Validity.}
A threat to external validity is that our empirical analysis focuses on the NPM ecosystem.
This choice is motivated by dataset availability, methodological tractability, and the existence of a substantial body of prior detection research.
While absolute statistics such as duplication rates or attack-type distributions may differ across ecosystems, the dataset quality issues identified in this study: semantic redundancy, attack-type skew, limited complexity, and sensitivity of evaluation outcomes to dataset curation---are not inherently specific to NPM.
We therefore expect our qualitative conclusions to generalize beyond JS packages, although empirical validation in other ecosystems remains an important direction for future work.

\section{Conclusion}
\label{sec:conclusion}

The reliability of malicious code detection approaches critically depends on the quality and representativeness of the datasets used for evaluation. In this paper, we conducted a comprehensive empirical study of publicly used NPM malicious code datasets and showed that common benchmarks suffer from systemic limitations, including pervasive semantic duplication, severe attack-type imbalance, and a dominance of low-complexity, explicitly triggered malicious behaviors. These properties substantially reduce effective behavioral diversity and can lead to systematic overestimation of detection performance. To enable principled analysis of these effects, we construct a curated dataset that controls for duplication, uses LLM-assisted attack-type labels with BKC human validation, and attaches complexity labels to malicious samples. Through controlled reproduction of four representative detection paradigms, we demonstrate that evaluation outcomes are highly sensitive to dataset curation choices, with performance differing by up to 20\% recall across samples of varying relative detection complexity. Overall, this work takes a step toward more rigorous and interpretable evaluation practices for malicious code detection, shifting the focus from maximizing benchmark scores to understanding when and why detection approaches truly generalize in real-world software supply chain security settings.

\section{Data Availability}
All of the code used in our work is available in our online appendix, which is available at \url{https://anonymous.4open.science/r/A-Closer-Look-at-the-Quality-of-NPM-Dataset-for-Malicious-Code-Detection-7AC6/}. 
Since our dataset contains malware from the real world, we will provide GitHub access for the dataset request based on ethical considerations regarding the purpose of using the data.

\bibliographystyle{ACM-Reference-Format}
\bibliography{ref}
\end{document}